\RequirePackage{fix-cm}
\documentclass[draft]{agujournal2019}
\usepackage{array}
\usepackage{url} 
\usepackage{lineno}
\usepackage[inline]{trackchanges} 
\usepackage{soul}
\usepackage{xcolor}
\usepackage{amsmath}
\usepackage{amssymb}
\makeatletter\def\NAT@parse{This is a fake natbib command to fool hyperref.}\let\agu@caption\@caption\makeatother
\usepackage[final,hidelinks,hyperfootnotes=false]{hyperref}
\makeatletter\let\@caption\agu@caption\makeatother
\newif\ifpreprint \preprinttrue
\ifpreprint \let\linenumbers\relax \else \linenumbers \fi
\draftfalse

\journalname{AGU Advances}

\makeatletter
\ifpreprint
  \def\@oddhead{\vbox to 0pt{\vss\centerline{\color{ltgray}\small Preprint}\vskip24pt}}
  \let\@evenhead\@oddhead
\fi
\makeatother

\newcommand{\orcidauthor}[2]{\ifpreprint\href{https://orcid.org/#1}{\includegraphics[scale=0.06]{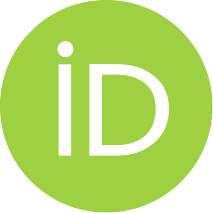}\hspace{1mm}#2}\else#2\fi}

\begin{document}

\title{A Deep Learning Weather Prediction Model That Learns Transferable Dynamics from Reanalysis: Evidence From an Out-of-Distribution Aquaplanet Test}

\authors{\orcidauthor{0000-0002-3918-4893}{William Yik}\affil{1}, \orcidauthor{0000-0002-6390-2584}{Dale Durran}\affil{1,2}, \orcidauthor{0000-0003-0297-0978}{Akshay Subramaniam}\affil{2}, \orcidauthor{0000-0003-2920-7585}{Cl\'{e}ment Bouvier}\affil{3}}

\affiliation{1}{Department of Atmospheric and Climate Science, University of Washington, Seattle, WA, USA}
\affiliation{2}{NVIDIA Corporation, Santa Clara, CA, USA}
\affiliation{3}{Institute for Atmospheric and Earth System Research/Physics, University of Helsinki, Helsinki, Finland}

\correspondingauthor{William Yik}{yikwill@uw.edu}

\begin{keypoints}
\item A deep learning weather model trained only on reanalysis grows realistic mid-latitude cyclones on an idealized aquaplanet
\item Other machine learning weather models revert toward Earth-like states with continental imprints on a planet with no land
\item Location information imprints the continents onto the aquaplanet, trading generalization for weather skill
\end{keypoints}

\begin{abstract}
Machine learning weather prediction (MLWP) models have revolutionized weather forecasting, matching or exceeding the skill of the best traditional, physics-based models, and there is growing interest in using them for climate prediction. Unlike weather prediction, however, climate prediction requires a model to generalize beyond its training data, which requires it to have learned atmospheric dynamics rather than the historical weather of Earth. Here, we show that DLESyM, a deep learning Earth system model trained solely on ERA5 reanalysis, has learned dynamics which transfer to an idealized aquaplanet it has never seen. We use the moist aquaplanet baroclinic wave test of Bouvier et al. (2024), with its analytic initial state, as a far out-of-distribution testbed. DLESyM maintains the zonally uniform aquaplanet state and propagates a small perturbation into a baroclinic wave which closely matches that of an ensemble of OpenIFS simulations. In contrast, other MLWP models revert to ERA5-like conditions with continental imprinting or become numerically unstable. DLESyM also remains competitive with IFS HRES in medium-range forecasts and produces a plausible response to a uniform 4 K increase in sea surface temperature. We attribute its generalization to the minimal location information in its inputs, which keeps it from memorizing Earth's geography, and to physical constraints which preserve its physical realism. In particular, adding a positional embedding to DLESyM improves its weather skill but imprints the continents of Earth onto the aquaplanet. Our results highlight the role of idealized tests in probing the learned physics of MLWP models alongside real world evaluations.
\end{abstract}

\section*{Plain Language Summary}
Artificial intelligence (AI) weather models now make forecasts that are as good as or better than traditional weather models, and there is interest in using them to predict future climate. A future climate, however, is something the model has never seen. A model which has memorized the past weather of Earth, rather than the physics behind it, may fail in this setting. We test this with an ocean-covered planet that has no continents and a simple, known starting state. Traditional weather models routinely use this type of test to check that they correctly solve the equations governing the atmosphere. Our model, DLESyM, keeps the simple state of this planet and grows a storm system which looks very similar to that of a traditional physics-based model, even though it was trained only on real world weather data. Other AI models instead redraw the continents of Earth on the ocean-covered planet. DLESyM is also skillful at forecasting real world weather and warms realistically when the ocean is warmed by 4 degrees. These results show that simple idealized tests can reveal whether an AI model has learned atmospheric physics, and they should be used alongside tests on the real Earth before AI models are trusted for climate prediction.

\section{Introduction}\label{sec:intro}

The past several years have seen an exponential increase in the number of machine learning weather prediction (MLWP) models \cite{pathak2022fourcastnet,lam2023learning,bi2023accurate,karlbauer2024advancing,lang2024aifs,kochkov2024neural,cresswell2025deep}. These are typically deep learning models trained on historical ERA5 reanalysis data \cite{hersbach2020era5}, and they have demonstrated medium-range forecasting skill matching or exceeding the best traditional, or physics-based, numerical weather prediction models. As such, there is increasing interest in using these models for longer timescale prediction such as subseasonal-to-seasonal \cite{chen2024machine,lang2026aifs,aitken2026designing} and climate \cite{cresswell2025deep,watt2025ace2,clark2025ace2,kochkov2024neural}.

Unlike weather prediction, where the priority is simply achieving the forecast with the lowest error, skillful climate prediction by nature requires a model to generalize beyond the historical data it was trained on. A future climate is a state which the model has never seen, so the model must have internalized the fundamental dynamics of the atmosphere, which hold in any climate, and not simply the geography and weather of present day Earth. \citeA{ullrich2025recommendations} similarly call for tests of physical consistency and out-of-sample behavior before machine learning based Earth system models are trusted.

To date, there are mixed results regarding the generalization capabilities of MLWP models. \citeA{hakim2024dynamical} and \citeA{bano2025ai} found that MLWP models respond realistically to localized perturbations, and \citeA{rackow2024robustness} and \citeA{meng2026deep} show that they maintain their skill in climate states outside of their training data. However, MLWP models are outperformed by physics-based models on heatwaves \cite{zhang2025numerical}, struggle to generate strong cyclones absent from their training data \cite{sun2025can}, and do not respect fundamental physical balances \cite{bonavita2024some}. The AI Model Intercomparison Project (AIMIP) found that MLWP models simulate the historical climate as well as a physics-based model but diverge in out-of-sample tests \cite{henn2026aimip}, and \citeA{hover2026spatial} showed that GraphCast and NeuralGCM fail when the planet is rotated or reversed in their coordinate system. All of these evaluations, however, retain the continents and topography of Earth, so they cannot fully separate what a model has learned about atmospheric dynamics from what it has learned about the geography of Earth.

In contrast, traditional models have a long history of hierarchical testing \cite{ullrich2025recommendations}. One well known test is the baroclinic wave test \cite{jablonowski2006baroclinic,ullrich2014proposed}, typically conducted on an aquaplanet with fixed sea surface temperature (SST). In the first part of the test, the model must maintain an analytically derived, unstable equilibrium without spurious waves or grid artifacts, and in the second, a small perturbation triggers a baroclinic wave whose development is evaluated. \citeA{bouvier2024analytical} recently extended this test to a moist aquaplanet with physics-based reference simulations in OpenIFS.

Aquaplanet baroclinic wave tests provide an idealized sandbox in which to evaluate MLWP models. The aquaplanet is far outside the training data of these models but governed by the same equations of motion as the real atmosphere, so a model which has learned those equations should make good predictions in both settings. It also removes land processes such as orographic drag and allows direct comparisons with traditional dynamical cores, which routinely run these tests.

\begin{figure}[ht]
  \centering
  \includegraphics[width=\textwidth,height=0.65\textheight,keepaspectratio]{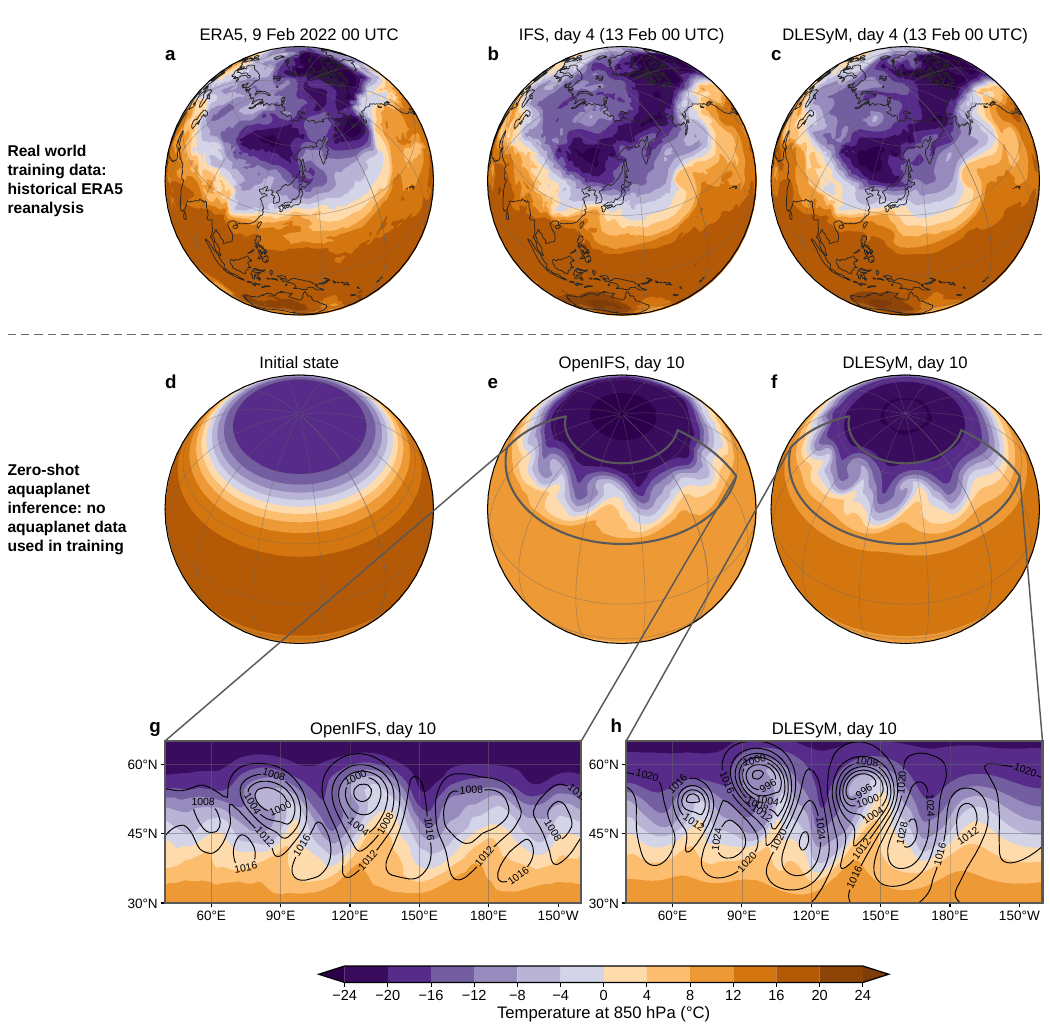}
  \caption{While trained only on historical ERA5 reanalysis, DLESyM can generalize to an idealized aquaplanet it has never seen. (a--c) Temperature at 850 hPa (T850) from (a) ERA5 at 00 UTC 9 February 2022, and forecasts from (b) IFS HRES and (c) DLESyM 4 days later, during which an explosive cyclone develops east of Japan. (d--f) Zero-shot aquaplanet inference: (d) the perturbed initial state of \citeA{bouvier2024analytical}, and (e) OpenIFS (16-member mean) and (f) DLESyM 10 days later. The bottom panels zoom into the gray boxes in (e) and (f), showing T850 (shading) and mean sea level pressure (contours, 4 hPa interval). Globes are orthographic projections centered on 140$^\circ$E, 45$^\circ$N.}
  \label{fig:headline}
\end{figure}

In this study, we show that the atmospheric component of the Deep Learning Earth System Model (DLESyM) \cite{cresswell2025deep, karlbauer2024advancing} has learned dynamics which transfer to this aquaplanet, despite being trained solely on ERA5. Figure~\ref{fig:headline} summarizes our main result. On the real Earth, DLESyM produces forecasts comparable to IFS HRES, the gold standard physics-based model. On the aquaplanet, without any retraining, DLESyM develops a baroclinic wave which closely matches that of OpenIFS, where several other leading MLWP models do not, and it produces a plausible response to a uniform increase in SST. We then trace this behavior to design choices in DLESyM, namely the minimal location information in its inputs and its physical constraints, which other models could share.

\section{DLESyM}\label{sec:model}

The Deep Learning Earth System Model (DLESyM) is a coupled deep learning atmosphere and ocean model which was among the first MLWP models to exhibit indefinite stability in long autoregressive rollouts \cite{cresswell2025deep}. In this work, we only use its atmospheric component with prescribed SST. Compared with the models of \citeA{karlbauer2024advancing} and \citeA{cresswell2025deep}, our version of DLESyM has a larger variable set, a few small changes to the architecture, a physically motivated symmetry, and constraints based on atmospheric physics. To isolate the effect of the physical constraints, we also evaluate DLESyM without its physical constraints. Text S1 and Figure S1 compare DLESyM with a version trained without both its physical constraints and reflectional equivariance.

\subsection{Architecture}\label{subsec:architecture}

\begin{figure}[ht]
  \centering
  \includegraphics[width=\textwidth,height=0.65\textheight,keepaspectratio]{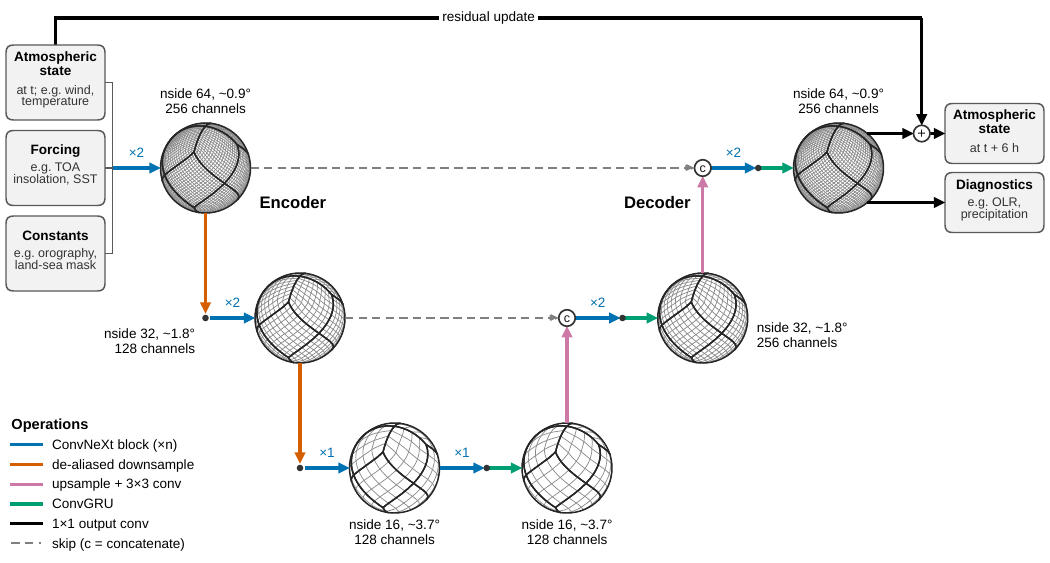}
  \caption{Architecture of DLESyM. Blocks are data (feature maps), drawn as HEALPix globes at the resolution of each level of the U-Net, and arrows are operations. The grid is coarsened from nside 64 (about 0.9$^\circ$) to nside 32 (about 1.8$^\circ$) and nside 16 (about 3.7$^\circ$). The long skip connection adds the predicted update to the input atmospheric state. Every layer is equivariant to reflection across the equator. For illustration, the HEALPix meshes are drawn at nside 16, 8, and 4.}
  \label{fig:architecture}
\end{figure}

DLESyM is based on the convolutional U-Net \cite{ronneberger2015unet} architecture of \citeA{karlbauer2024advancing}, which operates on the Hierarchical Equal Area isoLatitude Pixelization (HEALPix) grid \cite{gorski2005healpix}. On HEALPix, east is always the same direction relative to the convolutional stencil, so DLESyM can learn stencils which apply anywhere on Earth. The model operates at nside 64, or roughly 1$^\circ$ resolution, and its U-Net has three levels at nside 64, 32, and 16 with 256, 128, and 128 channels, respectively (Figure~\ref{fig:architecture}). Each level is built from ConvNeXt blocks \cite{liu2022convnet} with 3$\times$3 convolutions, two per level except at the coarsest level, which has one. Unlike \citeA{karlbauer2024advancing} and \citeA{cresswell2025deep}, DLESyM does not use dilated convolutions, so over one 6-hour step each output depends only on inputs within roughly 5000 km. In the decoder, a convolutional gated recurrent unit \cite{ballas2015delving} at every level carries a hidden state from one step of the model to the next. The model predicts the change in the atmospheric state over a 6-hour step, and it is trained by stepping forward four times to cover a 24-hour window. SST and sea ice concentration enter the model through a partial convolution \cite{liu2018image} which only uses ocean cells, where SST is defined.

Two further changes were revealed by the smooth, zonally uniform aquaplanet. First, the transposed convolutions of earlier versions produced checkerboarding artifacts \cite{odena2016deconvolution}, so we upsample with nearest neighbor interpolation followed by a local smoothing and a small learned convolution, and we replace average pooling with a de-aliased downsampling. Second, the padding scheme which \citeA{karlbauer2024advancing} introduced to apply 2D convolutions on the HEALPix grid propagated information poleward along the seams of the polar HEALPix faces. For the eight cases on the HEALPix grid with incomplete 3$\times$3 neighborhoods, we instead fill missing cells only using cells on the same latitude ring. Figure S2 compares this padding with that of \citeA{karlbauer2024advancing} at the polar face corners.

\begin{table}
  \caption{DLESyM Input and Output Variables}
  \centering
  \small
  \begin{tabular}{l l l l}
    \hline
    Name & Level(s) & ERA5 short name & Type \\
    \hline
    Geopotential & 10 levels$^{a}$ & z & Prognostic \\
    Temperature & 10 levels$^{a}$ & t & Prognostic \\
    Eastward wind & 10 levels$^{a}$ & u & Prognostic \\
    Northward wind & 10 levels$^{a}$ & v & Prognostic \\
    Specific humidity & 5 levels$^{b}$ & q & Prognostic \\
    Total column water vapor & Surface & tcwv & Prognostic \\
    Skin temperature & Surface & skt & Prognostic \\
    Surface pressure & Surface & sp & Prognostic \\
    \hline
    Mean sea level pressure & Surface & msl & Diagnostic \\
    2-meter air temperature & Surface & 2t & Diagnostic \\
    2-meter specific humidity & Surface & None$^{c}$ & Diagnostic \\
    10-meter eastward wind & Surface & 10u & Diagnostic \\
    10-meter northward wind & Surface & 10v & Diagnostic \\
    Net longwave radiation (6-hour accumulation)$^{d}$ & TOA & ttr & Diagnostic \\
    Net shortwave radiation (6-hour accumulation)$^{d}$ & TOA & tsr & Diagnostic \\
    Total precipitation (6-hour accumulation) & Surface & tp & Diagnostic \\
    Eastward turbulent surface stress (6-hour mean) & Surface & avg\_iews & Diagnostic \\
    Eastward gravity wave surface stress (6-hour mean) & Surface & avg\_iegwss & Diagnostic \\
    \hline
    Land-sea mask & N/A & lsm & Constant \\
    Orography & N/A & z (surface) & Constant \\
    Sine of latitude & N/A & None & Constant \\
    \hline
    Incoming shortwave radiation & TOA & None$^{e}$ & Forcing \\
    Sea surface temperature & Surface & sst & Forcing \\
    Sea ice concentration & Surface & siconc & Forcing \\
    \hline
    \multicolumn{4}{p{0.9\textwidth}}{\footnotesize $^{a}$50, 100, 150, 200, 300, 400, 500, 700, 850, and 1000 hPa. $^{b}$400, 500, 700, 850, and 1000 hPa. $^{c}$Computed from 2-meter dewpoint temperature (2d) and surface pressure. $^{d}$ERA5 fluxes are positive downward: tsr is incoming minus reflected shortwave, and ttr is negative, with magnitude equal to the outgoing longwave radiation. $^{e}$Computed from the date and time. TOA: top of atmosphere.} \\
  \end{tabular}
  \label{tab:variables}
\end{table}

Table~\ref{tab:variables} lists the variables of DLESyM, which has 48 prognostic and 10 diagnostic variables when each level is counted separately. Prognostic variables are both inputs and outputs, while diagnostic variables are only outputs and are never fed back into the model. We regrid ERA5 to the HEALPix grid at nside 64 and use 1980--2021 for training, 2022--2023 for validation, and 2024--2025 for testing. Notably, the only location-specific inputs to DLESyM are the land-sea mask, orography, and the sine of latitude. The sine of latitude is the only coordinate which appears in the equations of motion, through the Coriolis parameter $f = 2\Omega\sin\phi$, so it is the only coordinate we provide. DLESyM is not given longitude and does not use a learned positional embedding.

\subsection{Reflectional Equivariance}\label{subsec:equivariance}

A function is equivariant to a transformation if transforming its input transforms its output in the same way. For a model of the atmosphere, reflectional equivariance across the equator means that mirroring the input state, so that the Northern Hemisphere becomes the Southern Hemisphere and vice versa, simply mirrors the prediction. The equations of motion of the atmosphere have this property. If latitude $\phi$ is mapped to $-\phi$ and the sign of the northward wind is flipped, the Coriolis parameter $f = 2\Omega\sin\phi$ changes sign with it, and the reflected state evolves under exactly the same equations \cite[Appendix A]{hover2026spatial}. In other words, atmospheric dynamics have no preferred hemisphere.

Building such symmetries into neural networks is well established \cite{bronstein2021geometric,cohen2016group,weiler2019general,esteves2018learning,ballerin2025so3}, and building in the symmetries of the governing equations improves the generalization of models of fluid dynamics \cite{wang2021incorporating}. A model which does not respect this symmetry can learn unphysical hemispheric dependencies, for example behavior in the Northern Hemisphere which is really a correlate of its larger land fraction. To prevent this, we build the same rule into every layer of DLESyM. Under reflection, physical quantities fall into two kinds. Even quantities like temperature, geopotential, and eastward wind look the same in the mirrored atmosphere, while odd quantities like the northward wind and the sine of latitude change sign. Every feature map in DLESyM is also either even or odd, and each convolution acts the same way in both hemispheres. A filter which connects two quantities of the same kind is mirror symmetric across the equator, while a filter which connects an even and an odd quantity is mirror antisymmetric, in the same way that the northward gradient of temperature changes sign when the atmosphere is mirrored. Since these filters are determined by only part of their weights, the symmetry also reduces the number of free parameters of DLESyM from 11.8 million to 6.8 million (Text S2 derives the constrained filters and counts the parameters of each layer). Mathematically, let $X$ be the state of the atmosphere, $N$ be the DLESyM network, and $R$ be the transformation which reflects the atmosphere, the forcing, and the continents across the equator. Then DLESyM satisfies
\begin{equation}
  N(R(X), -\phi) = R(N(X, \phi))
  \label{eq:equivariance}
\end{equation}
by construction. Inputs which are symmetric about the equator, like the unperturbed aquaplanet, then produce outputs which are also symmetric, but this does not enforce zonally uniform outputs or prevent patterns shaped like continents.

\subsection{Physical Constraints}\label{subsec:constraints}

DLESyM contains several constraints motivated by atmospheric physics. Some of these constraints are hard constraints which are applied in the forward pass of the model at every 6-hour step, and others are soft constraints which add a penalty to the loss function during training.
\begin{itemize}
  \item Quasi-hydrostatic balance: Vertical pressure gradients very closely balance gravitational acceleration in all large scale flows, which ensures that the atmospheric mass field correctly relates to the temperature field. \citeA{subramaniam2025imposing} found that penalizing departures from this ``quasi-hydrostatic'' balance in the loss function of an MLWP model reduced its hydrostatic imbalance during forecasts and improved its geopotential skill beyond about 7 days, which motivates the further physical constraints we use here. Following them, we penalize between each pair of adjacent pressure levels $p_k < p_{k+1}$ the residual of the hydrostatic equation, which relates the thickness of each layer to its mean virtual temperature,
  \begin{equation}
    r_k = \frac{\Phi_k - \Phi_{k+1}}{R_d \ln(p_{k+1}/p_k)} - \frac{T_{v,k} + T_{v,k+1}}{2},
    \label{eq:hydrostatic}
  \end{equation}
  where $\Phi$ is geopotential, $R_d$ is the gas constant for dry air, and $T_v$ is virtual temperature.
  \item Dry air mass conservation: The dry air mass of a column is proportional to the dry surface pressure $p_d = p_s - g\,\mathrm{TCWV}$, where $p_s$ is the surface pressure, $g$ is gravity, and TCWV is the total column water vapor. After each step, we subtract the change in the global mean dry surface pressure over the step,
  \begin{equation}
    \Delta = \langle p_d(t + \Delta t) \rangle - \langle p_d(t) \rangle,
    \label{eq:dry_air}
  \end{equation}
  from the predicted surface pressure everywhere, where $\langle \cdot \rangle$ is the global mean. This correction keeps the global dry air mass fixed and is the same as the dry air mass constraint of ACE2 \cite{watt2025ace2}. Since the correction passes no gradient to the global mean, it gives the network no reason to conserve dry air mass on its own, and earlier versions of DLESyM trained with the correction alone drifted strongly in surface pressure when it was turned off. We therefore also penalize $\Delta$, the change predicted by the network before the correction, with the aim of keeping the correction a light touch rather than a crutch.
  \item Angular momentum: We penalize violations of the global axial angular momentum budget. The axial angular momentum of the atmosphere,
  \begin{equation}
    M = \frac{a^3}{g} \int \left( \int_{p_t}^{p_s} u \, dp + \Omega a \, p_s \cos\phi \right) \cos\phi \, d\sigma,
    \label{eq:aam}
  \end{equation}
  can only change through the friction and mountain torques exerted by the surface. Here $a$ is the radius of the Earth, $u$ is the eastward wind, $p_t = 50$ hPa is the top level of the model, and $d\sigma$ is the element of solid angle. We therefore penalize the residual
  \begin{equation}
    r_M = \frac{M(t + \Delta t) - M(t)}{\Delta t} - \left( T_f + T_m \right),
    \label{eq:aam_budget}
  \end{equation}
  where the friction torque $T_f = -a^3 \int \tau \cos\phi \, d\sigma$ is computed from the eastward turbulent and gravity wave stresses $\tau$ that the atmosphere exerts on the surface, which are outputs of the model, and the mountain torque is $T_m = -a^2 \int p_s \, \partial h / \partial \lambda \, d\sigma$, with $h$ the surface height and $\lambda$ longitude.
  \item Non-negativity: We clamp variables which cannot change sign so that they keep their physical sign. For example, specific humidity $q$ is replaced by $\max(q, 0)$, and the same is done for surface pressure, total column water vapor, precipitation, and the radiative fluxes. This hard constraint is applied in all versions of DLESyM.
\end{itemize}
Each soft constraint residual is scaled by a tolerance derived from the median magnitude of that residual in ERA5 over the training period and passed through the error-tolerant penalty of \citeA{subramaniam2025imposing}, which penalizes residuals within this tolerance only weakly and larger residuals quadratically. DLESyM is therefore primarily penalized for violations beyond those already present in ERA5. An adaptive loss weighting gives each soft constraint term the same weight as the loss of a single output variable. Text S3 gives the tolerance of each term and the adaptive weighting.

\subsection{Training}\label{subsec:training}

DLESyM is trained solely on ERA5 reanalysis \cite{hersbach2020era5} to minimize a mean squared error loss with adaptive per-channel weights over its 24-hour output window, using the Muon optimizer with a cosine learning rate schedule and an exponential moving average of the weights. DLESyM without constraints is trained from scratch for 150 epochs, and DLESyM is initialized from it and fine-tuned for 20 epochs with the physical constraints turned on. No aquaplanet data is used to train any version of DLESyM.

\section{The Aquaplanet Testbed}\label{sec:testbed}

\subsection{Background State, Perturbation, and Forcing}\label{subsec:background}

\begin{figure}[ht]
  \centering
  \includegraphics[width=\textwidth,height=0.65\textheight,keepaspectratio]{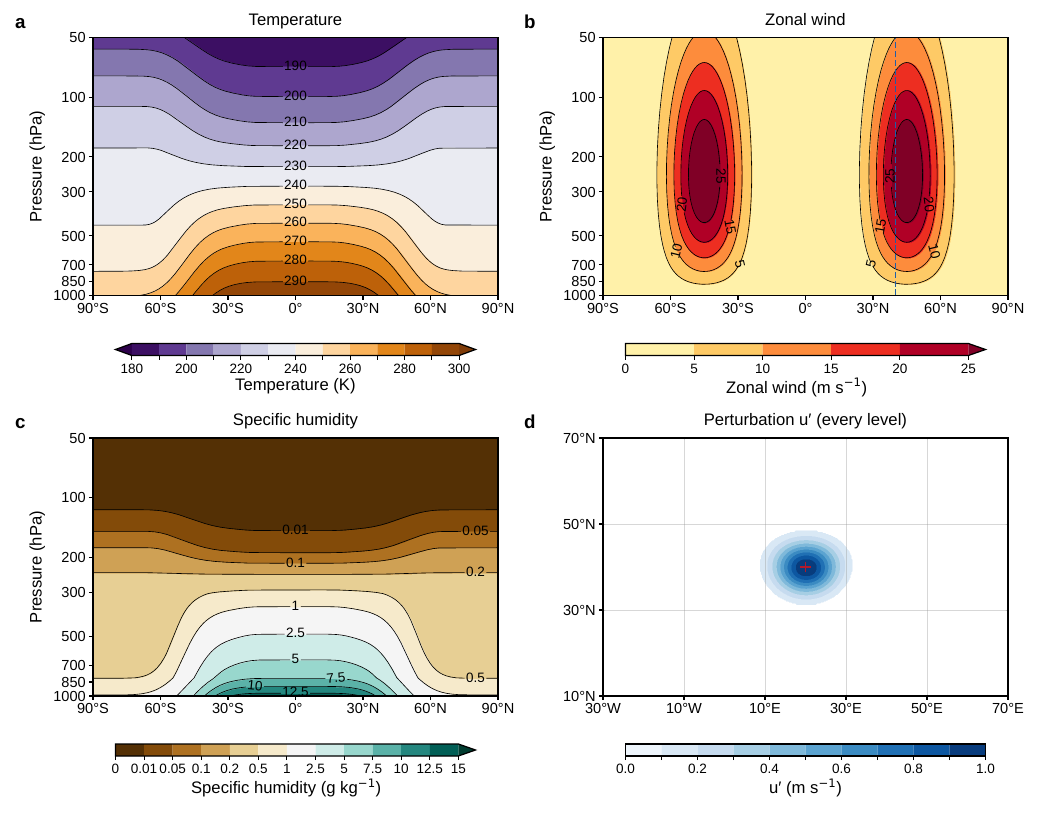}
  \caption{The aquaplanet initial state of \citeA{bouvier2024analytical}. Zonal mean cross sections of (a) temperature, (b) zonal wind speed, and (c) specific humidity. (d) Map of the zonal wind perturbation used to trigger the baroclinic wave: a uniform-with-height Gaussian centered at 20$^\circ$E, 40$^\circ$N with a maximum of 1 m s$^{-1}$ and a radius of about 640 km. The dashed line in (b) marks the latitude of the center of the perturbation.}
  \label{fig:initial_state}
\end{figure}

The background state for our aquaplanet simulations comes from \citeA{bouvier2024analytical}, who extended the baroclinic wave test of \citeA{jablonowski2006baroclinic} to a moist aquaplanet. This initial state is analytically derived to be an unstable equilibrium solution of the governing equations, so a perfect model of the atmosphere would maintain it indefinitely. It is zonally uniform and hemispherically symmetric, with a realistic meridional temperature gradient and jet streams (Figure~\ref{fig:initial_state}a--c). Any perturbation or model error seeds an instability which eventually breaks down this state, which makes these tests useful for identifying issues with model numerics or grid discretization \cite{jablonowski2006baroclinic,ullrich2014proposed}. We use the default parameters of \citeA{bouvier2024analytical}. The SST is fixed to the atmospheric temperature at the surface, and for every model the land-sea mask is set to ocean and orography to zero.

To trigger the baroclinic wave in the second part of the test, we follow \citeA{bouvier2024analytical} and add a Gaussian zonal wind perturbation of 1 m s$^{-1}$ which is uniform with height and centered on the jet stream in the Northern Hemisphere (Figure~\ref{fig:initial_state}d). The perturbation is much smaller than the background flow, so the wave is only detectable if a model reasonably maintains the unperturbed initial condition.

\label{subsec:insolation}Traditional models typically run baroclinic wave tests with their radiation schemes off, but MLWP models do not have separate components for different physical processes. Instead, we prescribe the same top of atmosphere incoming shortwave radiation for every model, including OpenIFS. To keep the initial state close to radiative balance, we choose the incoming shortwave at each latitude so that the absorbed shortwave balances the outgoing longwave radiation of the initial condition, both computed with the clear-sky RRTMG radiation code \cite{iacono2008radiative} in climlab \cite{rose2018climlab} (Text S4 describes how this field is built and how each model receives it). The resulting incoming shortwave depends only on latitude, ranges from 256 W m$^{-2}$ at the poles to 325 W m$^{-2}$ at the equator, and is held constant in time, so there is no diurnal or seasonal cycle. DLESyM and ACE2 receive this field as a top of atmosphere flux, and NeuralGCM and OpenIFS in place of their computed solar radiation. AIFS instead computes the cosine of the solar zenith angle, the time of day, and the day of the year from the date of the forecast. We replace its cosine of the solar zenith angle with the prescribed incoming shortwave divided by the solar constant and fix its time of day and day of year at 00 UTC on 20 March 2020, near the March equinox, so that it also sees no diurnal or seasonal cycle, although such constant values lie outside of its training data.

\subsection{OpenIFS Reference Ensemble}\label{subsec:openifs}

Our physics-based reference is OpenIFS, the open source version of the Integrated Forecasting System (IFS) of the European Centre for Medium-Range Weather Forecasts. Unlike \citeA{bouvier2024analytical}, who ran OpenIFS with its radiation scheme off, we run OpenIFS cycle 48r1 with full physics, including convection, clouds, radiation, and the interaction between clouds and radiation, for an apples-to-apples comparison with the MLWP models. We use TL159 resolution, roughly 125 km at the equator, with 137 vertical levels and fixed SST (Text S5 lists the full configuration). The cloud-radiation interaction in OpenIFS uses the Monte Carlo Independent Column Approximation (McICA) \cite{pincus2003fast}, which samples sub-grid cloud structure stochastically, so OpenIFS simulations started from the same initial condition diverge from one another. MLWP models trained with a mean squared error loss, on the other hand, tend to behave like ensemble means, smoothing out scales which they cannot predict \cite{lam2023learning,rasp2023weatherbench,bonavita2024some,mahesh2024huge,subich2025fixing}. We therefore run a 16-member OpenIFS ensemble with different McICA random seeds for both the unperturbed and perturbed cases, each for 15 days, and use its ensemble mean, referred to as OpenIFS throughout, for a fair comparison with the deterministic MLWP models. Figure S3 shows the individual members.

\subsection{Other MLWP Models}\label{subsec:other_models}

We compare DLESyM with three other MLWP models, all of which are trained on historical data from the real Earth\footnote{ACE2 and NeuralGCM are trained solely on ERA5, and AIFS is trained on ERA5 and then fine-tuned on operational IFS analyses.} and none of which are retrained on aquaplanet data. Every model receives the same initial condition, SST, and incoming shortwave radiation (Section~\ref{subsec:background}), and each is used as released. ACE2 and AIFS are run with Earth2Studio \cite{earth2studio}, and NeuralGCM is run with its publicly released code \cite{kochkov2024neural}.

\paragraph{ACE2} The Ai2 Climate Emulator 2 (ACE2) is a machine learning climate model trained on ERA5 at 1$^\circ$ resolution \cite{watt2025ace2}. It uses a spherical Fourier neural operator \cite{bonev2023spherical}, is stable for multidecadal rollouts, and has physical constraints such as dry air mass and moisture conservation.

\paragraph{AIFS} The Artificial Intelligence Forecasting System (AIFS) is the graph transformer MLWP model of the European Centre for Medium-Range Weather Forecasts \cite{lang2024aifs}, trained on ERA5 at 0.25$^\circ$, with state-of-the-art medium-range skill. We use version 2 of AIFS Single \cite{ecmwf2026aifssingle}, which includes the updates of \citeA{moldovan2025update} and additional training data.

\paragraph{NeuralGCM} The Neural General Circulation Model (NeuralGCM) is a hybrid physics-ML model which combines a spectral dynamical core with machine learning components that encode the input state and parameterize other processes \cite{kochkov2024neural}, and it produces realistic variability across many temporal scales \cite{chen2025hierarchical}. We use its 1.4$^\circ$ deterministic version with its surface pressure fixer on, which holds the global mean of the logarithm of surface pressure fixed so that the mass of the atmosphere is conserved.

\subsection{Metrics}\label{subsec:metrics}

We quantify how well each model maintains the unperturbed aquaplanet state with two metrics, both computed for 2-meter air temperature and surface pressure. The first is the root mean square error (RMSE) of the zonal mean relative to the analytic initial state, weighted by the cosine of latitude, which is adapted from Equation 23 of \citeA{bouvier2024analytical} and measures drift in the zonally uniform background state. The second is the global zonal standard deviation, the square root of the area-weighted global mean of the variance along each latitude circle, which measures the departure of a model from a zonally uniform state. For OpenIFS, both metrics are computed for each ensemble member and then averaged. For the baroclinic wave, we track the minimum mean sea level pressure of the leading low and otherwise compare the structure of the wave qualitatively.

\section{Results}\label{sec:results}

\subsection{DLESyM is a Skillful Weather Prediction Model}\label{subsec:skill}

\begin{figure}[ht]
  \centering
  \includegraphics[width=\textwidth,height=0.65\textheight,keepaspectratio]{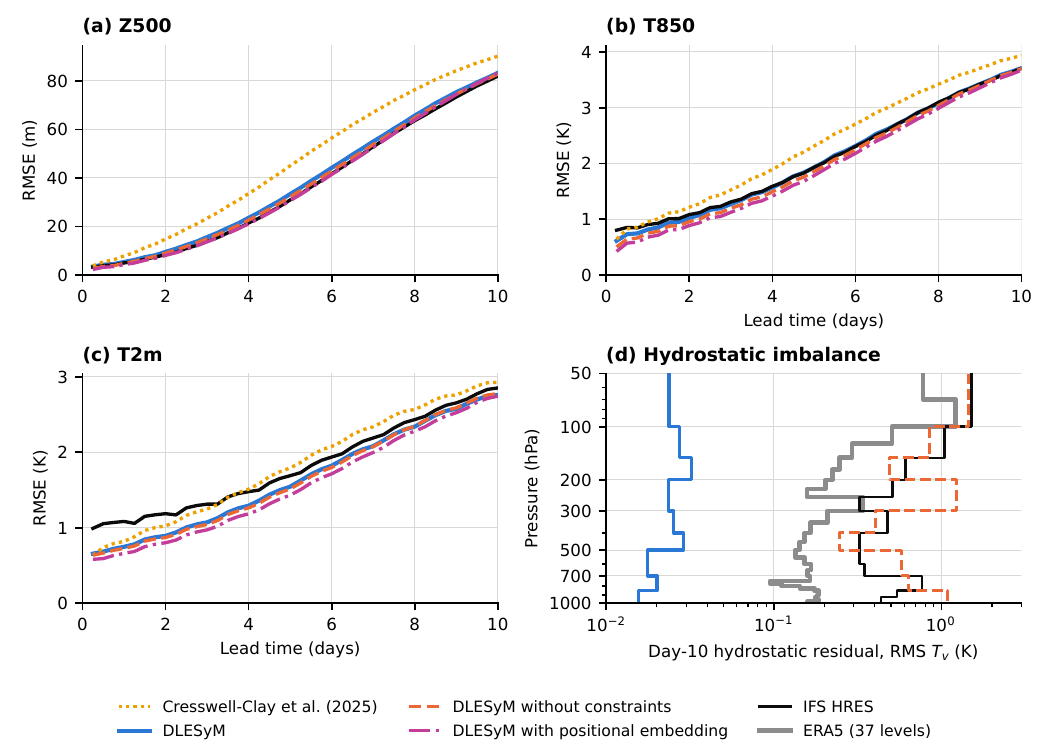}
  \caption{(a--c) Global RMSE against ERA5 of (a) 500 hPa geopotential, (b) 850 hPa temperature, and (c) 2-meter air temperature, averaged over 205 forecasts initialized twice weekly during 2024--2025, for the DLESyM of \citeA{cresswell2025deep}, DLESyM, DLESyM without constraints, DLESyM without constraints with a positional embedding (Section~\ref{subsec:ablation}), and IFS HRES from the ECMWF open data archive, shown to 10 days, its longest lead time. (d) Root mean square hydrostatic residual (Equation~\ref{eq:hydrostatic}) of each layer at 10 days for the 186 of these forecasts with every level available, each on its own levels: 10 for DLESyM, 13 for IFS HRES, and 37 for ERA5 at the same valid times (note the log scale)}
  \label{fig:rmse}
\end{figure}

We first confirm that DLESyM is a skillful weather prediction model on the real Earth. Many frontier MLWP models outperform DLESyM in medium-range skill \cite{lam2023learning,lang2024aifs,price2025gencast}. Rather, we compare it with IFS HRES to show that its ability to generalize does not come at the expense of real world skill (Figure~\ref{fig:rmse}). Overall, DLESyM is comparable to IFS HRES across all three variables. At 5 days, its RMSE is 8\% higher than that of IFS HRES for 500 hPa geopotential, equal for 850 hPa temperature, and 9\% lower for 2-meter air temperature. Note that verifying against ERA5 favors models trained on ERA5, particularly near the surface and at short lead times, where IFS HRES differs from ERA5 even at the initial time (Figure~\ref{fig:rmse}c). DLESyM also improves on the DLESyM of \citeA{cresswell2025deep}, reducing the ratio of its 500 hPa geopotential RMSE to that of IFS HRES at 5 days from 1.46 to 1.08. The physical constraints come at a small cost in skill, increasing the 500 hPa geopotential RMSE by about 4\% at 5 days relative to DLESyM without constraints. In contrast, adding location information to DLESyM without constraints (Section~\ref{subsec:ablation}) reduces its RMSE at 5 days by about 5\% for all three variables, an advantage which disappears by 10 days. Lastly, DLESyM keeps its hydrostatic residual near 0.02 K in every layer at 10 days, compared with 0.25--1.45 K without constraints and 0.32--1.51 K for IFS HRES (Figure~\ref{fig:rmse}d). Much of the residual on coarse vertical levels is truncation error rather than imbalance, as ERA5 on its 37 levels has residuals of only 0.1--0.5 K below 100 hPa.

\subsection{Zero-Shot Generalization to the Aquaplanet}\label{subsec:equilibrium}

\begin{figure}[p]
  \centering
  \includegraphics[width=\textwidth]{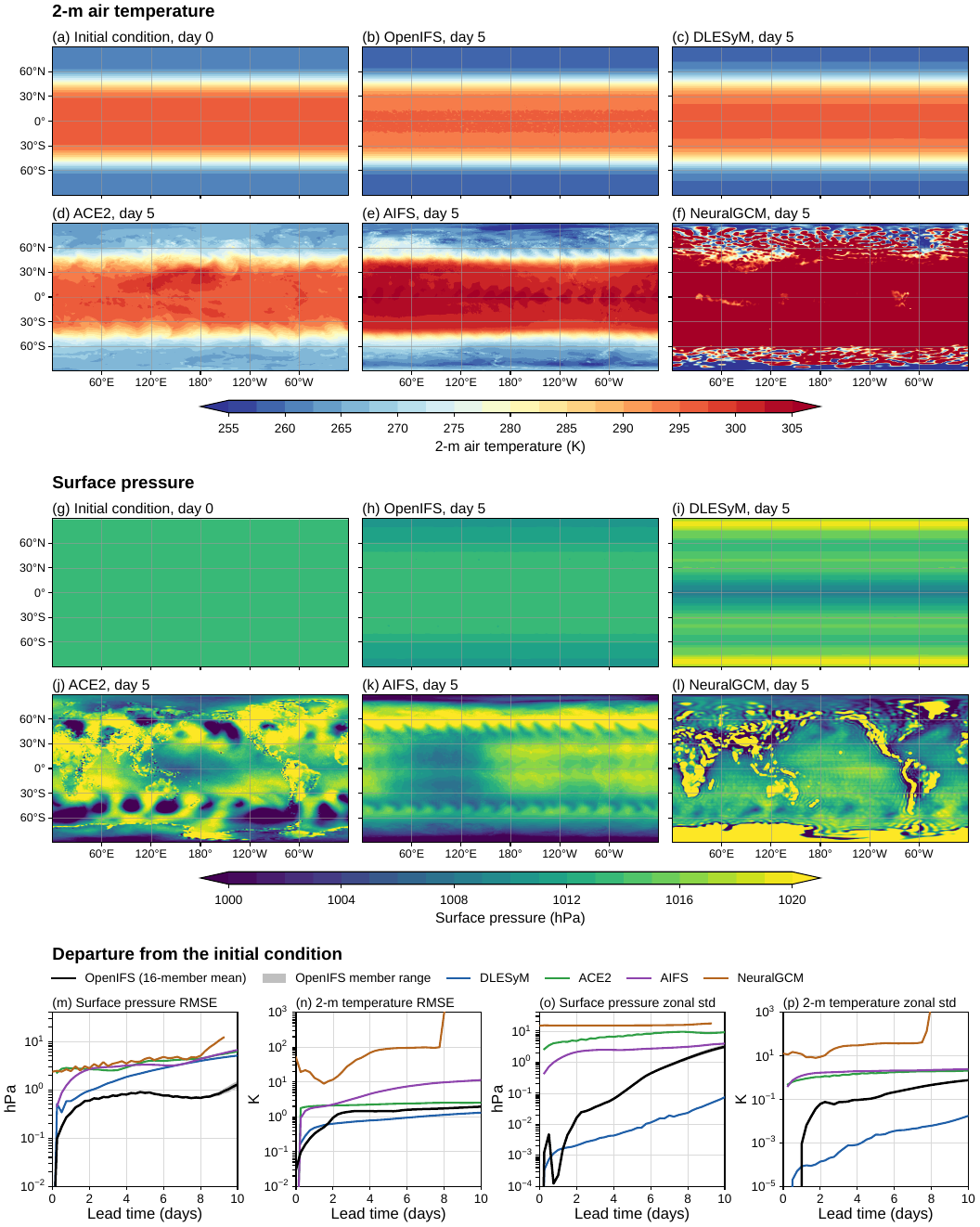}
  \caption{(a--f) 2-meter air temperature of the unperturbed aquaplanet at the initial time and 5 days later for OpenIFS, DLESyM, ACE2, AIFS, and NeuralGCM. (g--l) Same as (a--f) but for surface pressure. (m, n) RMSE of the zonal mean relative to the analytic initial state and (o, p) global zonal standard deviation of surface pressure and 2-meter air temperature. In (m--p), the OpenIFS metrics are computed for each member, with their mean in black and their range shaded. NeuralGCM does not output 2-meter air temperature, so temperature at 1000 hPa is used instead, and its lines end once its output becomes not a number (NaN). DLESyM does not output 2-meter air temperature at the initial time.}
  \label{fig:unperturbed}
\end{figure}

Figure~\ref{fig:unperturbed} shows the 2-meter air temperature and surface pressure for each model 5 days into the unperturbed aquaplanet simulation. OpenIFS, unsurprisingly, maintains the initial state. Despite being trained solely on ERA5, DLESyM also maintains the zonally uniform, hemispherically symmetric aquaplanet state. It shows a meridional pattern in surface pressure (Figure~\ref{fig:unperturbed}i), a drift in its zonal mean discussed in Section~\ref{subsec:limitations}, but no continental imprinting or spurious weather systems. In contrast, ACE2 and AIFS already revert toward ERA5-like real world conditions by day 5, with spurious weather systems and anomalies which follow the geography of Earth, most evident in the continental imprints in the surface pressure of ACE2 (Figure~\ref{fig:unperturbed}j). AIFS also shows continental imprints, though weaker, such as a warm Greenland in 2-meter air temperature and higher surface pressure over South America (Figure~\ref{fig:unperturbed}e, k), along with broader warming over Eurasia and cooling over North America (Figure S4 shows these anomalies from the zonal mean along with the coastlines of Earth). NeuralGCM becomes unrealistic from the very start of the simulation, its surface pressure is imprinted with the outlines of the continents (Figure~\ref{fig:unperturbed}l), and its output becomes not a number (NaN) after 9.5 days. Its learned encoder, decoder, and column physics receive a positional embedding and location fields like longitude, and the continents are already imprinted on its first encoded state, before the dynamical core takes its first step (Figure S5 shows its surface pressure after encoding the initial state). This failure is therefore not an inherent flaw of the hybrid design of NeuralGCM, which pairs a dynamical core with learned physics, but of the location information given to its learned components. \citeA{hover2026spatial} found similar issues with NeuralGCM when the land-sea distribution is changed.

In Figure~\ref{fig:unperturbed}m--p, ACE2, AIFS, and NeuralGCM depart from a zonally uniform state immediately, with zonal standard deviations orders of magnitude larger than those of OpenIFS and DLESyM from the first time step on (Figure~\ref{fig:unperturbed}o, p). At day 5, the zonal standard deviation of surface pressure is 0.0065 hPa in DLESyM and 0.18 hPa in OpenIFS, whose stochastic cloud-radiation interactions break the zonal symmetry of its members, while it has grown to 7.2 hPa in ACE2, 2.5 hPa in AIFS, and 15 hPa in NeuralGCM. The RMSE of the zonal mean (Figure~\ref{fig:unperturbed}m, n) instead measures drift in the background state. For 2-meter air temperature, DLESyM has the smallest RMSE among the models tested, 0.85 K at day 5 compared with 1.46 K in OpenIFS, 2.3 K in ACE2, and 6.0 K in AIFS. For surface pressure, its RMSE lies between that of OpenIFS and those of ACE2 and AIFS, reflecting the drift in its zonal mean. The zonal mean averages out continental imprinting, so this metric understates the departures of ACE2 and AIFS.

Taken together, DLESyM is the only MLWP model among those tested which reasonably maintains the unperturbed aquaplanet state, a prerequisite for the second part of the test since the perturbation is much smaller than the departures of the other models from the initial state.

\subsection{Baroclinic Wave Test}\label{subsec:wave}

\begin{figure}[ht]
  \centering
  \includegraphics[width=\textwidth,height=0.65\textheight,keepaspectratio]{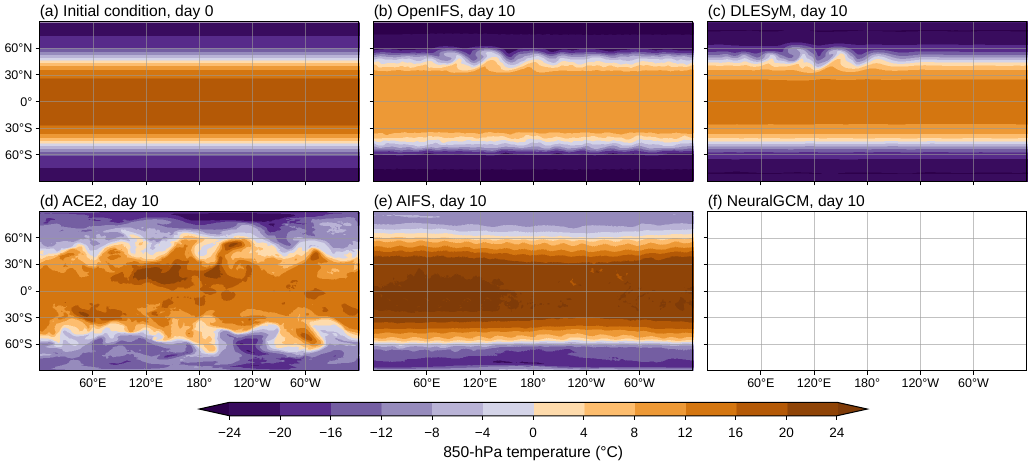}
  \caption{Temperature at 850 hPa of the perturbed aquaplanet at the initial time and 10 days later for OpenIFS, DLESyM, ACE2, and AIFS. NeuralGCM is not plotted since its output is not a number (NaN) by 9 days.}
  \label{fig:perturbed}
\end{figure}

\begin{figure}[ht]
  \centering
  \includegraphics[width=\textwidth,height=0.65\textheight,keepaspectratio]{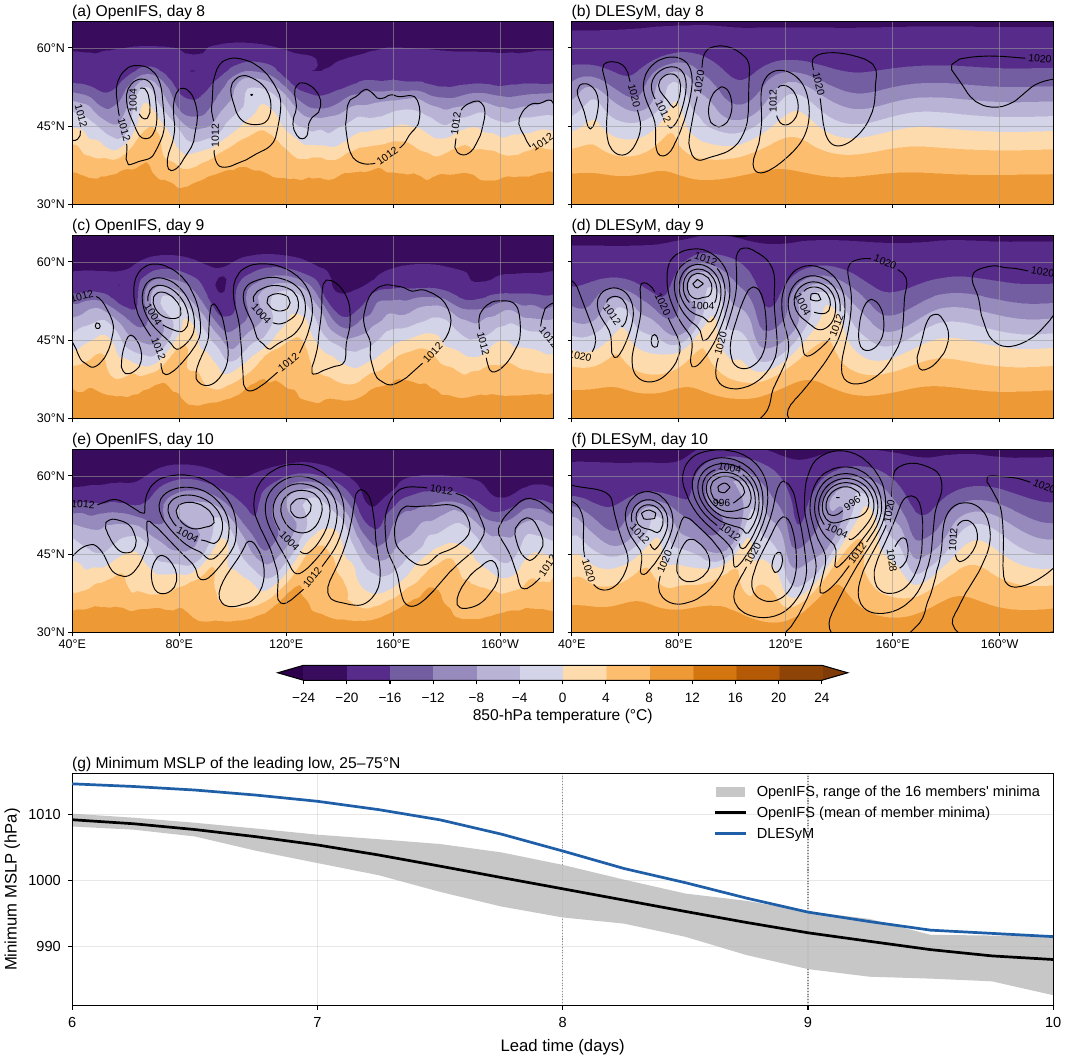}
  \caption{(a--f) Temperature at 850 hPa (shading) and mean sea level pressure (contours, 4 hPa interval) in the Northern Hemisphere wave sector (40--220$^\circ$E, 30--65$^\circ$N) for OpenIFS and DLESyM at 8, 9, and 10 days after the perturbation. (g) Minimum mean sea level pressure of the leading low (between 25 and 75$^\circ$N) from 6 to 10 days for DLESyM and the mean (solid black) and range (shading) of the minima of the individual OpenIFS members.}
  \label{fig:lifecycle}
\end{figure}

The second part of the test evaluates how a model propagates a small local perturbation, which triggers a packet of baroclinic waves along the jet stream, each associated with an extratropical cyclone. Figure~\ref{fig:perturbed} shows the temperature at 850 hPa of each model 10 days after the perturbation. In OpenIFS and DLESyM, the wave train stands out clearly against the zonally uniform background state, and the two models show waves of very similar shape and scale. In contrast, no coherent wave train can be identified in ACE2, whose temperature field now resembles the weather of Earth, or in AIFS, which drifts to a much warmer state. NeuralGCM becomes numerically unstable by 9 days.

Since DLESyM is the only MLWP model we tested that maintains the unperturbed aquaplanet state, we focus on the DLESyM-OpenIFS comparison from here on. Figure~\ref{fig:lifecycle} shows the growth of the baroclinic wave in a limited domain for both models. At 8 days, both models show weak, closed low pressure systems along the jet. Over the next two days, rapid intensification occurs as the systems progress eastward, and by 10 days the deepest lows are flanked by both upstream and downstream cyclones. The frontal structure within the extratropical cyclone system and the cold air intrusion into the low pressure cores in DLESyM show close similarity to OpenIFS. The wave in DLESyM propagates slightly faster, with its low pressure centers sitting somewhat east of those in OpenIFS (Text S6 quantifies this offset), and its high pressure systems sit in a higher background pressure, a result of the drift in its zonal mean surface pressure.

Figure~\ref{fig:lifecycle}g shows the minimum mean sea level pressure of the leading low as a function of lead time. Because averaging out-of-phase lows produces a shallower minimum, we compute the minimum of each OpenIFS member individually. Before about 8 days, the minimum in DLESyM is a few hPa higher than in OpenIFS, again reflecting its drift in surface pressure. From 9 days on, the leading low in DLESyM deepens at a rate comparable to the individual OpenIFS members, reaching 991 hPa at 10 days compared with a mean of 988 hPa and a range of 982--992 hPa across the members.

Overall, these results demonstrate that DLESyM has internalized atmospheric dynamics which apply on both the real Earth and the aquaplanet, a desirable but non-trivial property for trustworthy MLWP models, as the failure of the other models shows.

\subsection{Effect of the Physical Constraints and Location Information}\label{subsec:ablation}\label{subsec:conservation}

\begin{figure}[ht]
  \centering
  \includegraphics[width=\textwidth,height=0.8\textheight,keepaspectratio]{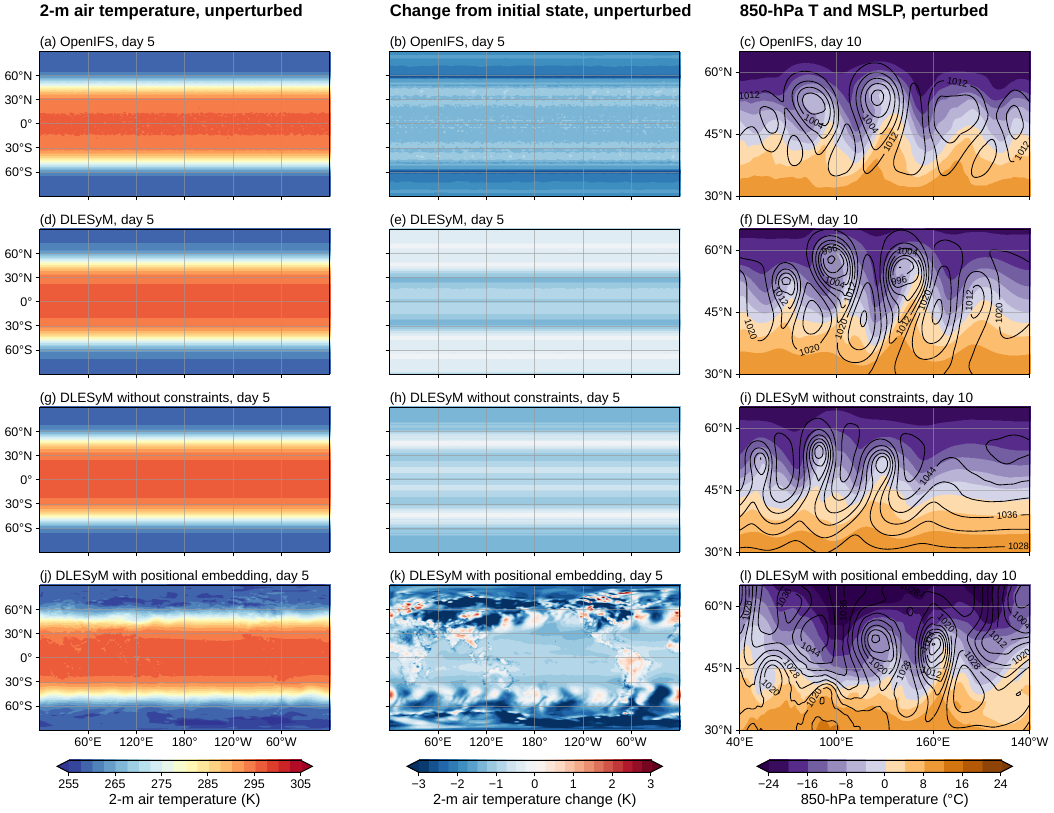}
  \caption{Rows: OpenIFS, DLESyM, DLESyM without constraints, and DLESyM without constraints with a positional embedding. (a, d, g, j) 2-meter air temperature and (b, e, h, k) its change from the initial state 5 days into the unperturbed aquaplanet simulation. (c, f, i, l) Temperature at 850 hPa (shading) and mean sea level pressure (contours, 4 hPa interval) 10 days into the perturbed simulation in the wave sector.}
  \label{fig:ablation}
\end{figure}

We first ask whether the physical constraints of DLESyM are responsible for its generalization by comparing DLESyM with DLESyM without constraints (Figure~\ref{fig:ablation}). The constraints work as intended on the aquaplanet. Without them, the dry air mass of DLESyM drifts steadily, increasing its global mean surface pressure by about 11 hPa over the first 5 days, while with them the drift is negligible (about 0.01 Pa at day 5). Its hydrostatic imbalance grows to about 0.9 K within 5 days without the constraints but stays near 0.02 K with them, and its angular momentum budget residual is smaller and steadier with them (Figure S6 shows all three over the first 10 days). Since the soft constraints were only imposed on the real Earth, this is itself a test of generalization.

However, DLESyM without constraints still maintains the zonally uniform aquaplanet state, with no continental imprinting or spurious weather systems (Figure~\ref{fig:ablation}g, h). The main difference is the drift in global mass, which makes the RMSE of its zonal mean surface pressure roughly five times that of DLESyM (11.7 hPa compared with 2.3 hPa at day 5; Figure S7a). In the perturbed simulation, DLESyM without constraints develops a baroclinic wave of similar structure and amplitude to DLESyM and OpenIFS (Figure~\ref{fig:ablation}c, f, i), but in a background of anomalously high pressure, so its leading low appears about 30 hPa shallower than in DLESyM at 10 days (Figure S7c). Relative to the zonal mean, however, the depth of the low is nearly identical in the two models ($-24.7$ hPa compared with $-25.8$ hPa). Thus, the physical constraints are not what prevents DLESyM from reverting to ERA5-like states. Rather, they remove a drift in global mass which would otherwise distort the background state in which the baroclinic wave develops.

We also trained DLESyM without constraints with the kind of location information used by most other MLWP models. We add a learned positional embedding, an array of trainable values with one value for every grid cell and channel, to the feature maps after the first level of the U-Net. This lets the network learn a separate adjustment for every location, similar to the positional embedding of ACE2 and the trainable node features of AIFS. This model also receives the cosine of latitude and the sine and cosine of longitude, and it is trained without reflectional equivariance and with a few smaller differences (Text S7 lists every difference between the two models). Within 5 days, its 2-meter air temperature on the unperturbed aquaplanet develops patterns in the shapes of the continents of Earth, such as Africa and South America, along with spurious weather systems in the mid-latitudes, with changes from the initial state of up to 8 K (Figure~\ref{fig:ablation}j, k). In the perturbed simulation, its baroclinic wave develops alongside spurious high pressure systems exceeding 1040 hPa (Figure~\ref{fig:ablation}l). Since reflectional equivariance alone does not prevent continent-shaped patterns (Section~\ref{subsec:equivariance}), we attribute this imprinting to the location information. At the same time, this model has the lowest RMSE of our models on the real Earth through about 7 days (Figure~\ref{fig:rmse}a--c). Location information can therefore increase weather skill, but at the cost of generalization.

\subsection{Response to a Uniform 4 K SST Increase}\label{subsec:p4k}

\begin{figure}[ht]
  \centering
  \includegraphics[width=\textwidth,height=0.65\textheight,keepaspectratio]{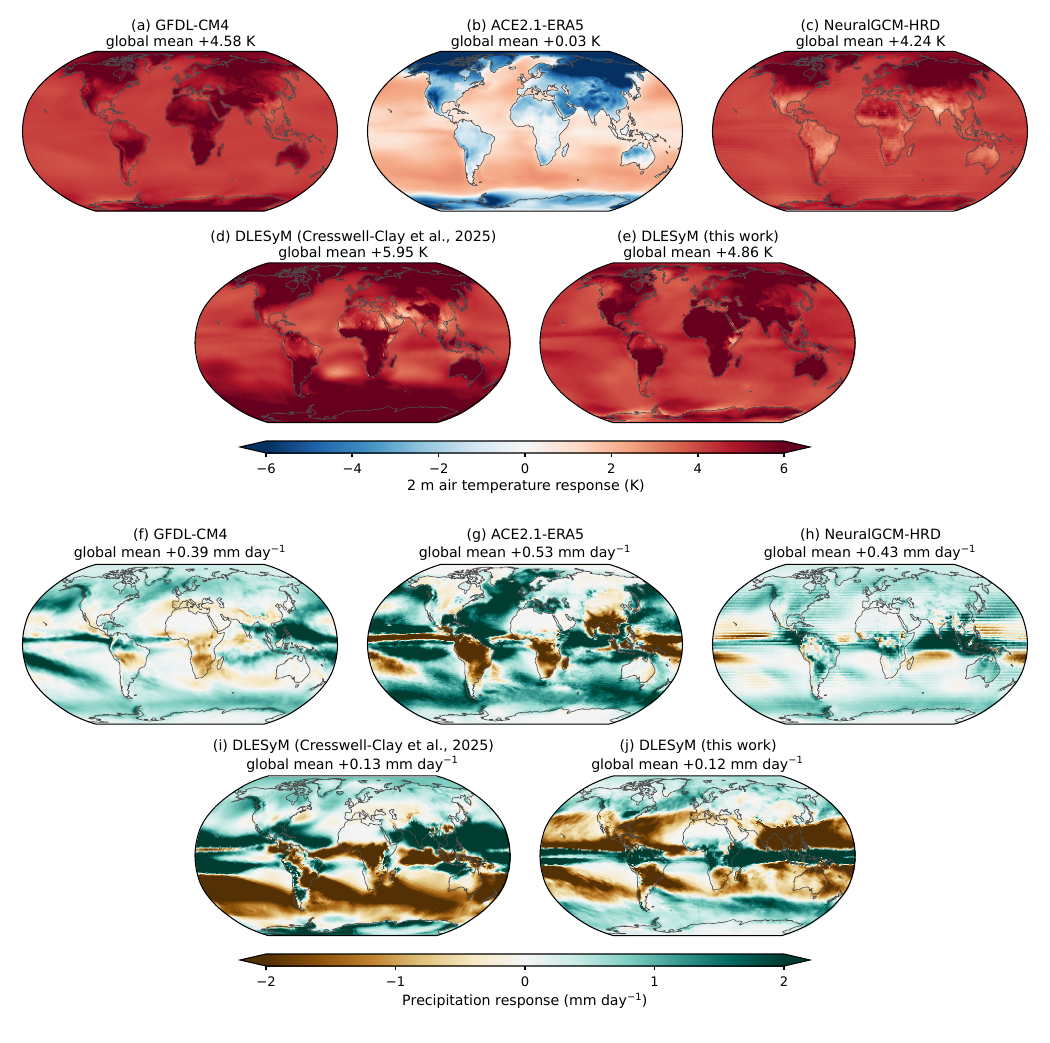}
  \caption{Annual mean response to a uniform 4 K increase in SST under the AIMIP protocol for (a, f) GFDL-CM4, (b, g) ACE2.1-ERA5, (c, h) NeuralGCM-HRD, (d, i) the DLESyM of \citeA{cresswell2025deep}, and (e, j) DLESyM (this work). (a--e) 2-meter air temperature response and (f--j) precipitation response. The GFDL-CM4 response is averaged over 1979--2014, and the responses of the other AIMIP models are from the AIMIP Phase 1 data \cite{henn2026aimip}.}
  \label{fig:p4k}
\end{figure}

Lastly, we test DLESyM in a warmer climate, the direction most relevant to climate prediction. Following the AIMIP protocol \cite{henn2026aimip}, we force DLESyM with historical SST and with historical SST uniformly increased by 4 K, and compute the difference. There is no correct answer for this test, but physics-based climate models suggest a plausible response, such as 2-meter air temperature warming which roughly matches the SST increase over the ocean and is enhanced over land \cite{sutton2007land,byrne2013land,henn2026aimip}. Figure~\ref{fig:p4k} compares the response of DLESyM with that of GFDL-CM4, a physics-based climate model, and three other machine learning models from AIMIP. DLESyM warms by 4.9 K globally and 4.3 K over the ocean, close to the 4.6 and 4.2 K of GFDL-CM4, and it warms more over land than over the ocean, though its land/ocean warming ratio of 1.47 is larger than the 1.32 of GFDL-CM4. This improves on the DLESyM of \citeA{cresswell2025deep}, which warms by 5.2 K over the ocean, more than the SST increase itself, and whose spatial pattern of warming differs more from GFDL-CM4 (root mean square difference of 3.6 K compared with 1.0 K). The precipitation response is where DLESyM differs most from GFDL-CM4. Its global mean precipitation increases by only 4.2\%, compared with 13.2\% in GFDL-CM4, and it concentrates its increase in a narrow band along the equator flanked by drying in the subtropics, whereas GFDL-CM4 shows a broader increase over the oceans. Although this response may be overdone, its pattern is consistent with the robust expectation that wet regions get wetter and dry regions get drier as the climate warms \cite{held2006robust}.

\section{Discussion}\label{sec:discussion}

\subsection{Possible Reasons for the Generalization of DLESyM}\label{subsec:why}

Our findings raise the question of why DLESyM generalizes to the aquaplanet when the other tested MLWP models do not. Since the models differ in architecture, inputs, training procedure, and resolution all at once, we cannot isolate a single cause, but the ways in which the other models fail, the design of DLESyM, and our ablations point to a few likely reasons.

The reversion of ACE2 and AIFS toward ERA5-like states which follow the geography of Earth demonstrates that these models have, to some extent, memorized the geography of Earth, and NeuralGCM shows that a physics-based dynamical core alone does not guarantee generalization if the learned components of the model have absorbed this geography. Text S8 details the inputs given to each model.

We believe the generalization of DLESyM is primarily a result of its minimal location information. DLESyM uses only a land-sea mask, orography, and the sine of latitude as location-specific inputs, while other MLWP models typically receive latitude and longitude or use positional embeddings. The governing equations of the atmosphere are invariant to location apart from latitude, which appears in the Coriolis parameter, so a machine learning model of the atmosphere should also ideally learn a representation of the dynamics which is invariant to location. Detailed coordinate information or a positional embedding instead allows models to memorize specific locations on Earth. Section~\ref{subsec:ablation} shows this directly, as the same network with a positional embedding imprints the continents onto the aquaplanet while gaining medium-range skill on the real Earth. Location information may therefore lend models skill in weather prediction \cite{rasp2023weatherbench} while preventing them from generalizing to states like the aquaplanet, a rearranged Earth \cite{hover2026spatial}, or even a warmer climate \cite{rackow2024robustness}.

Beyond its location information, DLESyM uses operators which are consistent with its grid and the symmetries of the atmosphere: the HEALPix grid, the upsampling and padding which remove artifacts on a zonally uniform state (Section~\ref{subsec:architecture}), and reflectional equivariance. The physical constraints keep the global mass and hydrostatic balance of DLESyM close to those of OpenIFS (Section~\ref{subsec:ablation}), although DLESyM without constraints also avoids reverting to ERA5-like states.

Importantly, none of these features are unique to DLESyM. Minimal location information, physical constraints, and symmetry-preserving operators are design choices rather than features of one particular code base, and we expect that other models with these properties would also generalize well to the aquaplanet. Existing MLWP models could also be changed to help them generalize, for example by removing longitude and positional embeddings or building in symmetries of the governing equations, and the test described in Section~\ref{sec:testbed} provides a straightforward way to check whether such changes help.

\subsection{Idealized Testing of MLWP Models}\label{subsec:idealized}

Protocols for evaluating the generalization of MLWP models are emerging, such as AIMIP \cite{henn2026aimip} and the spatial generalization tests of \citeA{hover2026spatial}, which test properties that idealized tests cannot, such as the climate a model produces and its response to forcing. Idealized tests complement these efforts with a simplified sandbox in which to probe the physics a model has learned and compare it with traditional models. The aquaplanet is far outside of the training distribution but not outside of the physical laws which we hope models extract from their training data, so any skillful model of the atmosphere should succeed there. We therefore advocate that MLWP models intended for climate prediction be evaluated with idealized tests alongside real world evaluations, in line with \citeA{ullrich2025recommendations}.

\subsection{Limitations}\label{subsec:limitations}

There are several limitations to this work. We evaluate only one analytic background state, with the default parameters of \citeA{bouvier2024analytical}, and all models in this work run at roughly 1$^\circ$ resolution or coarser. Our comparison of deterministic MLWP models with the OpenIFS ensemble mean (Section~\ref{subsec:openifs}) also assumes that models trained with a mean squared error loss behave like ensemble means, for which there is evidence \cite{lam2023learning,rasp2023weatherbench,bonavita2024some,mahesh2024huge,subich2025fixing}.

Even with full physics in OpenIFS, the comparison between DLESyM and OpenIFS is not fully apples-to-apples, and some differences remain. While the dry air mass constraint holds the global mean surface pressure of DLESyM fixed, DLESyM redistributes mass meridionally, so that by 5 days its zonal mean surface pressure ranges from about 1008 to 1020 hPa compared with about 1011 to 1014 hPa in OpenIFS (Figure~\ref{fig:unperturbed}i). This drift likely causes the higher background pressure of its baroclinic wave, which also propagates slightly faster than in OpenIFS (Section~\ref{subsec:wave}). More fundamentally, most MLWP models, including DLESyM, have no explicit representation of clouds \cite{lam2023learning,bi2023accurate}, although they may learn the effects of clouds on the large-scale state latently from their training data. OpenIFS instead carries prognostic clouds and parameterizes their formation and their interaction with radiation \cite{tiedtke1993representation,hogan2018flexible}. This difference in philosophy is likely behind much of the remaining difference between the two models (Figure S8 compares their albedo and outgoing longwave radiation). There may also be physical laws or constraints which DLESyM still violates, and identifying them is a promising direction for future work.

Finally, idealized tests are a probe of the learned physics of a model rather than a requirement for climate prediction. AIMIP shows that NeuralGCM simulates the historical climate well \cite{henn2026aimip}, yet it fails on the aquaplanet, so success on the aquaplanet does not replace climate evaluation, but it builds trust in the out-of-sample behavior of a model.

\section{Conclusions}\label{sec:conclusions}

We have shown that a deep learning weather prediction model trained solely on historical reanalysis can learn atmospheric dynamics which transfer to a planet it has never seen. DLESyM forecasts the real Earth within 8\% of IFS HRES at 5 days for every variable we evaluate, and without any aquaplanet data in training, it maintains the zonally uniform aquaplanet state of \citeA{bouvier2024analytical} and propagates a small perturbation into a baroclinic wave with a family of surface cyclones that closely matches an ensemble of OpenIFS simulations. Other MLWP models, including a hybrid physics-ML model with a traditional dynamical core, instead revert toward ERA5-like states with continental imprinting or become numerically unstable.

We attribute the generalization of DLESyM to the minimal location information in its inputs and to its physical constraints, both of which other models could also share. In particular, adding a positional embedding to DLESyM improves its medium-range skill but imprints the continents of Earth onto the aquaplanet, while the physical constraints remove a drift in global mass and keep DLESyM in hydrostatic balance. More broadly, idealized tests like this one should sit alongside real world evaluations such as AIMIP as MLWP models are applied to climate prediction. To support this, we release the aquaplanet initial conditions, prescribed incoming shortwave radiation, and evaluation code.

\section*{Open Research}
The DLESyM code, trained model weights, aquaplanet initial conditions, prescribed incoming shortwave radiation, the modified OpenIFS code and configuration used for the reference ensemble, and the scripts used to run every model and produce the figures will be made openly available in a public repository with a DOI upon acceptance for publication. ERA5 reanalysis \cite{hersbach2020era5} is available from the Copernicus Climate Data Store, and IFS HRES forecasts are available from the ECMWF open data archive. Our OpenIFS code is modified from cycle 48r1 of OpenIFS, which is openly available under the Apache 2.0 license at \url{https://github.com/ecmwf-ifs/openifs}. ACE2 and AIFS were run with Earth2Studio \cite{earth2studio} using their publicly released weights \cite{ecmwf2026aifssingle}, and NeuralGCM with its publicly released code \cite{kochkov2024neural}. The AIMIP model output is available from \citeA{henn2026aimip}.

\acknowledgments

WY is supported by the U.S. Department of Energy, Office of Science, Office of Advanced Scientific Computing Research, Department of Energy Computational Science Graduate Fellowship under Award Number DE-SC0025528. DD is supported by the Office of Naval Research under Grant N00014-24-12528. Computing for this research was supported by the NVIDIA Academic Grants program through an allocation of H100s on Brev. Additional computing resources were provided by the National Energy Research Scientific Computing Center (NERSC), a Department of Energy User Facility using NERSC award DDR-ERCAP [0036065] and NERSC award BER-ERCAP [0037588]. CB is supported by the Research Council of Finland (grant number 377822).

\bibliography{references}

\end{document}